\documentclass[journal]{IEEEtran}
\IEEEoverridecommandlockouts

\usepackage{amssymb}
\usepackage[cmex10]{amsmath}
\usepackage{stfloats}
\usepackage{graphicx}
\usepackage{tabularx}
\usepackage{cite}
\usepackage{url}
\usepackage{booktabs}

\begin{document}

\title{Token Communication for End-Edge-Cloud AI Services: Framework, Applications, and Challenges}

\author{Zhouxiang Zhao, 
        Zhaohui Yang, 
        Xu Gan, 
        Zhaoyang Zhang,~\IEEEmembership{Senior Member,~IEEE,}\\
        Yuanwei Liu,~\IEEEmembership{Fellow,~IEEE,}
        and Jiangzhou Wang,~\IEEEmembership{Fellow,~IEEE}
        
\thanks{Zhouxiang Zhao, Zhaohui Yang, and Zhaoyang Zhang are with the College of Information Science and Electronic Engineering, Zhejiang University, and also with Zhejiang Key Laboratory of Multimodal Communication Networks and Intelligent Information Processing, Hangzhou 310027, China (e-mails: \{zhouxiangzhao, yang\_zhaohui, ning\_ming\}@zju.edu.cn).}
\thanks{Xu Gan and Yuanwei Liu are with the Department of Electrical and Electronic Engineering, The University of Hong Kong, Hong Kong, China (e-mails: \{eee.ganxu, yuanwei\}@hku.hk).}
\thanks{Jiangzhou Wang is with the National Mobile Communications Research Laboratory, Southeast University, Nanjing 210096, China (e-mail: j.z.wang@seu.edu.cn).}
}

\maketitle

\begin{abstract}
Large artificial intelligence (AI) models are changing wireless services from human-consumed content delivery to model-mediated intelligence. At the model interface, information exchanged among end devices, edge servers, cloud models, and autonomous agents is encoded and processed as tokens. This article proposes token communication (ToC) as a model-native interface between distributed AI computation and wireless transmission. Unlike conventional bit-centric designs, ToC treats tokens as schedulable, protectable, recoverable, and task-aware traffic units while retaining digital transmission. We define the communication objects of ToC and show that the token-to-packet granularity mismatch arises because service success depends on token utility and recoverability, whereas network reliability is applied to packets. We then develop a cross-layer framework that links computation placement, tokenizer and model interfaces, token selection, dependency-aware packetization, radio adaptation, model-side recovery, and feedback. The probabilistic token graph (PTG) is designed to represent joint token utility, dependencies, and recoverability. Human-centric and agent-centric applications illustrate how ToC supports diverse services across end, edge, and cloud nodes. A wearable visual question answering (VQA) case study further demonstrates the joint benefits of task-aware token selection and unequal error protection, motivating future research on end-edge-cloud orchestration, interoperability, security, and practical deployment.
\end{abstract}

\IEEEpeerreviewmaketitle

\section{Introduction}
\IEEEPARstart{L}{arge} artificial intelligence (AI) models, such as large language models (LLMs) and vision-language models (VLMs), are shifting wireless services from human-consumed content delivery toward model-mediated intelligence~\cite{Chen_2024,Du_2024}. Lightweight terminal models handle sensing and urgent responses, edge models process local context, and cloud models provide broad knowledge and complex reasoning. Computing power networks (CPNs) coordinate these heterogeneous resources and their links~\cite{10065579,10508191}. Smart glasses, robots, and autonomous agents can therefore run one service across end, edge, and cloud nodes~\cite{Liu_2026_AgentNative}.

Tokens are the handoff objects of these services. 
Text, visual, and audio tokens carry multimodal evidence; plan, tool, memory, and action tokens support agent workflows; and key-value (KV) states connect model stages. Their value depends on the task. A traffic-light token or robot command may decide the outcome, whereas background tokens can often be omitted or recovered.

Wireless networks protect packets rather than task evidence. One packet may mix tokens with different values, and one useful token group may span several packets. This creates a token-to-packet granularity mismatch: protocol reliability is defined over packets, while service success depends on the utility and recoverability of their tokens. Semantic and task-oriented communication provides the foundation for this view~\cite{Gunduz_2023}. Token communication (ToC) complements continuous-feature and joint source-channel coding (JSCC) designs~\cite{8723589} by exposing discrete tokens that can be selected, packetized, protected, cached, and recovered through digital protocols~\cite{11175596}. ToC does not replace bits or packets. It maps token attributes to channel coding, unequal error protection (UEP), hybrid automatic repeat request (HARQ), and radio scheduling~\cite{11481106}.

\begin{figure*}[t]
    \centering
    \includegraphics[width=\linewidth]{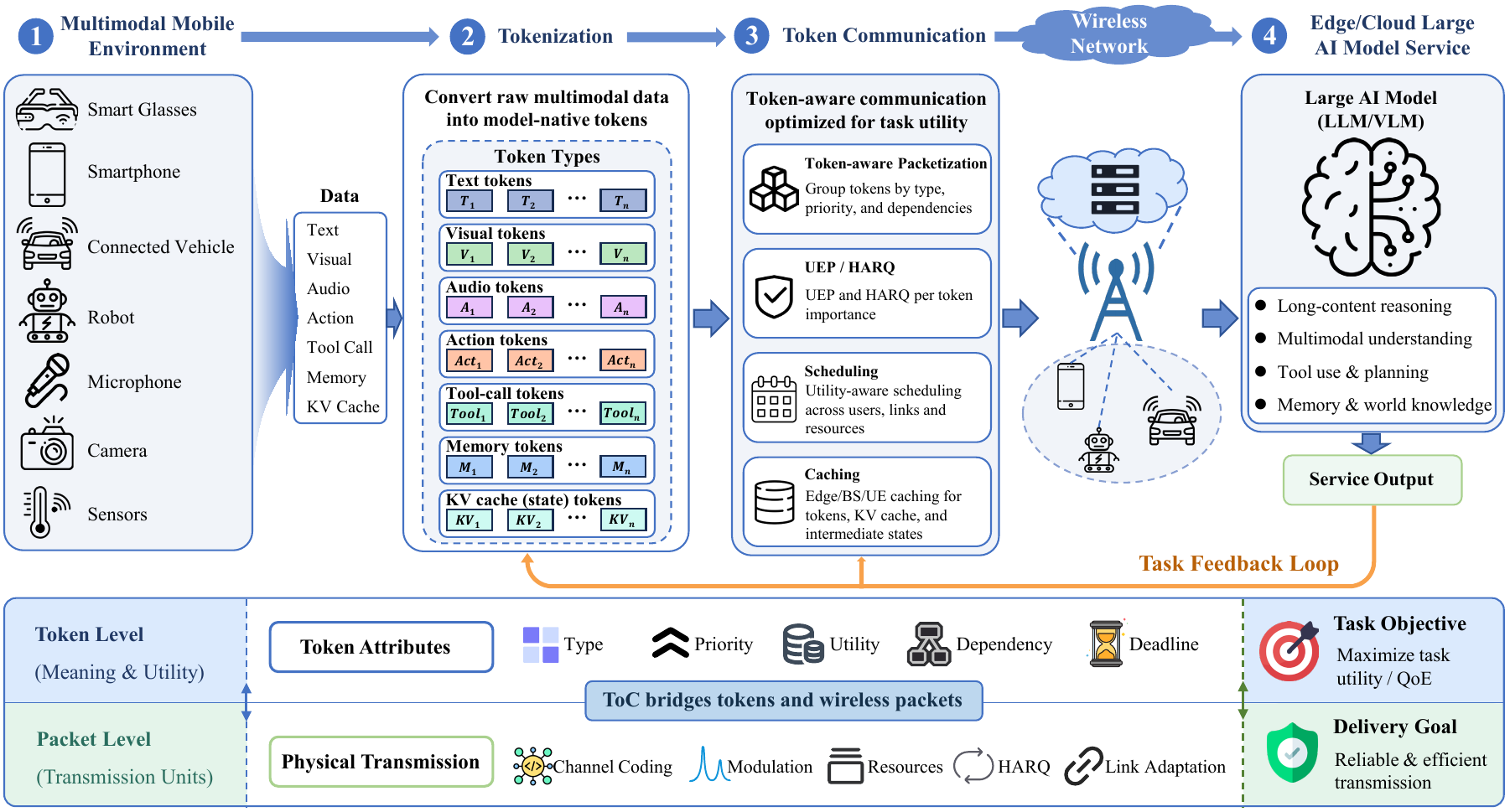}
    \caption{Conceptual view of ToC for end-edge-cloud AI services.}
    \label{fig:toc_concept}
\end{figure*}

Recent studies have investigated information-bottleneck token transmission and diffusion-based resource control~\cite{Wei_2026,11603760}. A unified service view is still needed to connect token computation, model interfaces, packet delivery, recovery, and feedback. This article develops that view, as illustrated in Fig.~\ref{fig:toc_concept}. To the best of our knowledge, this is the first article that discusses ToC in the context of end-edge-cloud AI services. The main contributions are summarized as follows.

\begin{itemize}
    \item \textbf{Service model and task-aware reliability.} We define the model-native objects and token computation chain of end-edge-cloud ToC services. We distinguish discrete tokens from continuous features and relate task-conditioned reliability to the token-to-packet granularity mismatch.
    \item \textbf{Cross-layer operation and probabilistic token graph.} We link computation placement and model interfaces with token selection, packetization, radio adaptation, model-side recovery, and feedback. A probabilistic token graph (PTG) captures joint utility and recoverability to support token-subset selection, correlated-loss control, and recovery decisions.
    \item \textbf{Application taxonomy and deployment guidance.} We organize human-centric and agent-centric services by their token computation and communication flows. A wearable visual question answering (VQA) case study illustrates the joint benefit of task-aware selection and UEP, and the analysis identifies requirements for orchestration, interoperability, security, and deployment.
\end{itemize}

\section{ToC for End-Edge-Cloud AI Services}
This section follows tokens through an end-edge-cloud service. It identifies the token computation stages and exchanged objects, compares representation choices, and separates local importance from joint utility and task-conditioned reliability.

\subsection{From Raw Data to Model-Native Tokens}
An AI service begins with sensed data, a prompt, or an internal state. A tokenizer or encoder converts this input into identifiers, embeddings, or model states. Text, visual, and audio tokens represent multimodal evidence, while prompt, plan, tool, memory, and action tokens support interactive and agent workflows. Learned discrete visual representations already provide a practical basis for this exchange~\cite{NIPS2017_7a98af17,wang2024emu3nexttokenpredictionneed}. A token's modality describes its content, and its role in the service determines why delivery matters.

Input tokens carry intent and evidence, intermediate tokens connect model stages, and output tokens return answers, tool requests, or actions. Inputs often retain source redundancy, intermediate states depend on a specific model interface, and compact outputs can directly change a human or physical decision. A missing background patch and a missing robot command therefore need different treatment even when their payload sizes are similar.

Token computation can be divided across the end, edge, and cloud. An end node can tokenize sensed data, filter private content, and run a lightweight model. An edge node can fuse modalities, select task-relevant tokens, cache context, or execute part of the inference chain. A cloud model can perform complex reasoning and difficult recovery. Placement may change with device energy, wireless conditions, edge queues, model availability, privacy, and the task deadline. The orchestration platform uses this resource state internally, while ToC carries the resulting tokens and their task-related attributes.

\subsection{Discrete-Token and Continuous-Feature Transmission}
A discrete-token transmitter sends an identifier from a finite vocabulary or codebook. A receiver with the matched interface maps it to a model input. The identifier is a digital payload that supports encryption, channel coding, caching, prioritization, and retransmission. Its boundary also allows a deadline, reliability class, or recovery hint to be assigned to a token or token group. Reception can then be recorded as correct delivery, erasure, or substitution.

Continuous-feature transmission instead carries an embedding or latent vector and measures quality through feature distortion or task performance. Learned JSCC can support compact edge inference, and continuous states remain useful between tightly coupled model partitions. This article focuses on discrete identifiers because they connect model objects directly to packet operations. This compatibility comes with a requirement: the endpoints must agree on the tokenizer, codebook, and model version.

\subsection{Token Utility and Task-Conditioned Reliability}
ToC reliability is determined by the task utility retained after transmission and model-side recovery. The utility of an individual token depends on the prompt, model, available context, reasoning state, and service deadline. Consequently, the same token error can have different effects across tasks and interaction stages. A visual patch that is redundant for one query may become decisive after the prompt changes, while an action token can remain critical even when its payload is small. The reliability target is therefore the preservation of sufficient task evidence within the service deadline.

\begin{figure}[t]
    \centering
    \includegraphics[width=\linewidth]{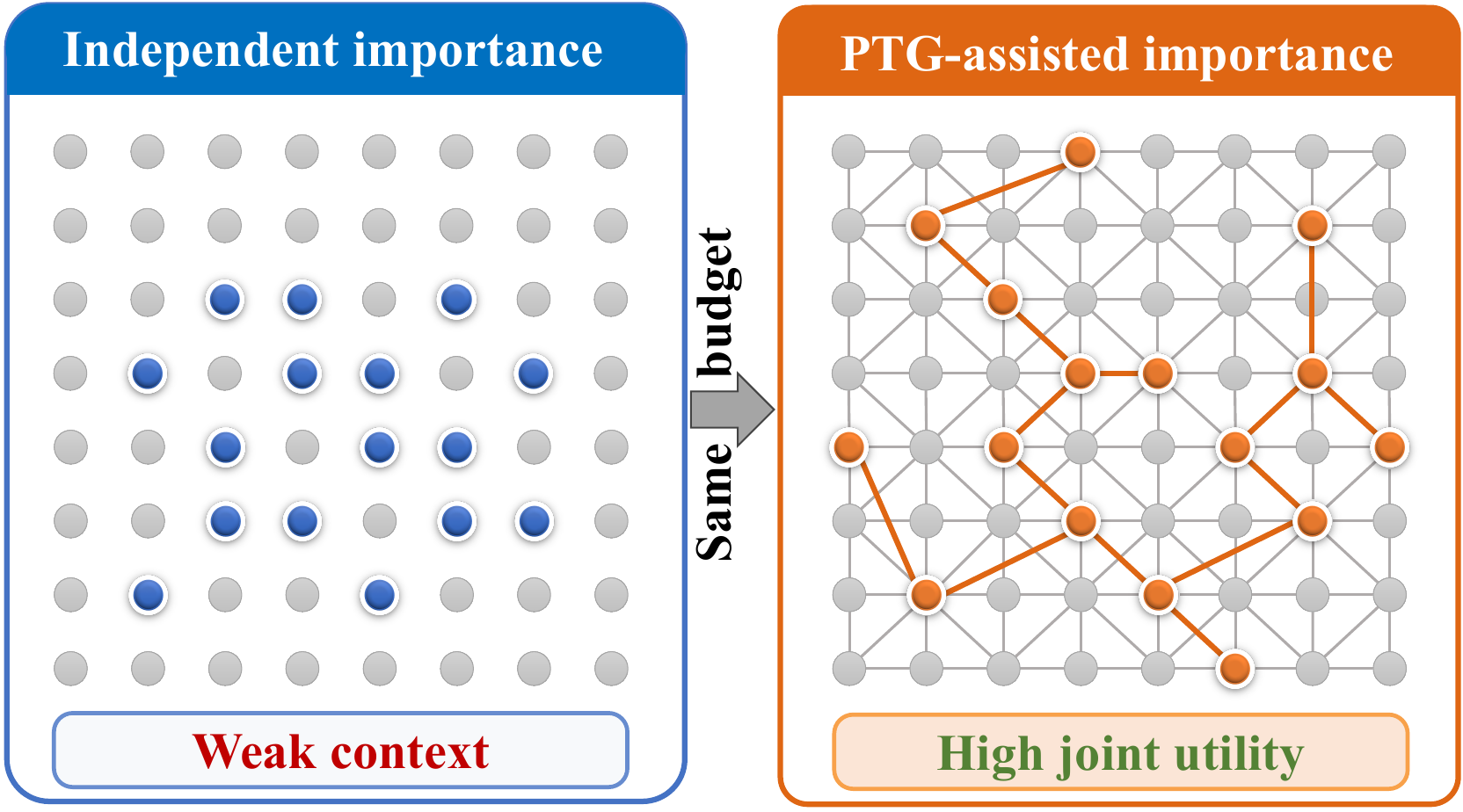}
    \caption{An illustration of PTG-assisted token selection.}
    \label{fig:ptg}
\end{figure}

Attention, confidence, and object grounding provide local importance evidence. Pointwise scores, however, cannot show whether tokens are complementary, redundant, or mutually recoverable. In wearable VQA, an object, a reference object, and their spatial relation may jointly answer a question even if none has the highest standalone score. Thus, we propose PTG to convert local evidence into a joint utility estimate, as shown in Fig.~\ref{fig:ptg}.

PTG vertices represent tokens or token groups. Node potentials encode local importance and task uncertainty, while probabilistic edges capture semantic, spatial, and recovery relationships~\cite{11006980}. Image-token edges can reflect grid distance, object membership, and prompt-conditioned attention. Agent-token edges can connect plans, tool calls, and results. A new prompt or service state reweights the graph, and graphical-model inference updates the joint utility and recoverability of candidate subsets.

Under a limited budget, independent ranking may select several high-score patches that repeat the same evidence. PTG-assisted selection instead favors a useful subgraph, such as the queried object, a reference object, and their relation. The PTG is thus a task-conditioned representation of joint evidence rather than another pointwise ranking method.

Joint utility and recoverability determine the consequence of token errors. A task-critical error removes indispensable evidence; a recoverable error removes context that neighboring tokens or model priors can reconstruct; and an irrelevant error does not affect the current decision. A task-conditioned token error budget specifies which losses remain acceptable for a target in accuracy, completion, control stability, latency, or quality of experience (QoE). Token error rate remains useful for link diagnosis, but importance-weighted retention, receiver confidence, and recovery status better indicate whether the service can continue. The same number of token errors can therefore lead to different recovery or retransmission decisions.

\subsection{Token-to-Packet Granularity Mismatch}
Wireless systems encapsulate tokens in packets, transport blocks, and code blocks. One packet may mix tokens with different utilities, deadlines, and recovery needs, while one useful token set may span several packets. A decoding failure therefore removes a specific subset whose service effect is not predicted by packet size. A large packet of redundant background content may be dispensable, whereas a small intent or action packet may stop the task. This misalignment is the token-to-packet granularity mismatch.

ToC bridges the two granularities with content-independent token descriptors for utility class, deadline, dependency, and recoverability. Packet feedback reports delivery, delay, and retransmission outcomes; model feedback reports task confidence, unresolved token groups, and recovery status. Together they guide packetization, protection, retransmission, additional evidence, and model-side recovery. The next section places these decisions in a closed-loop framework.

\section{Cross-Layer Framework for Joint Token Computation and Communication}
\begin{figure}[t]
    \centering
    \includegraphics[width=\linewidth]{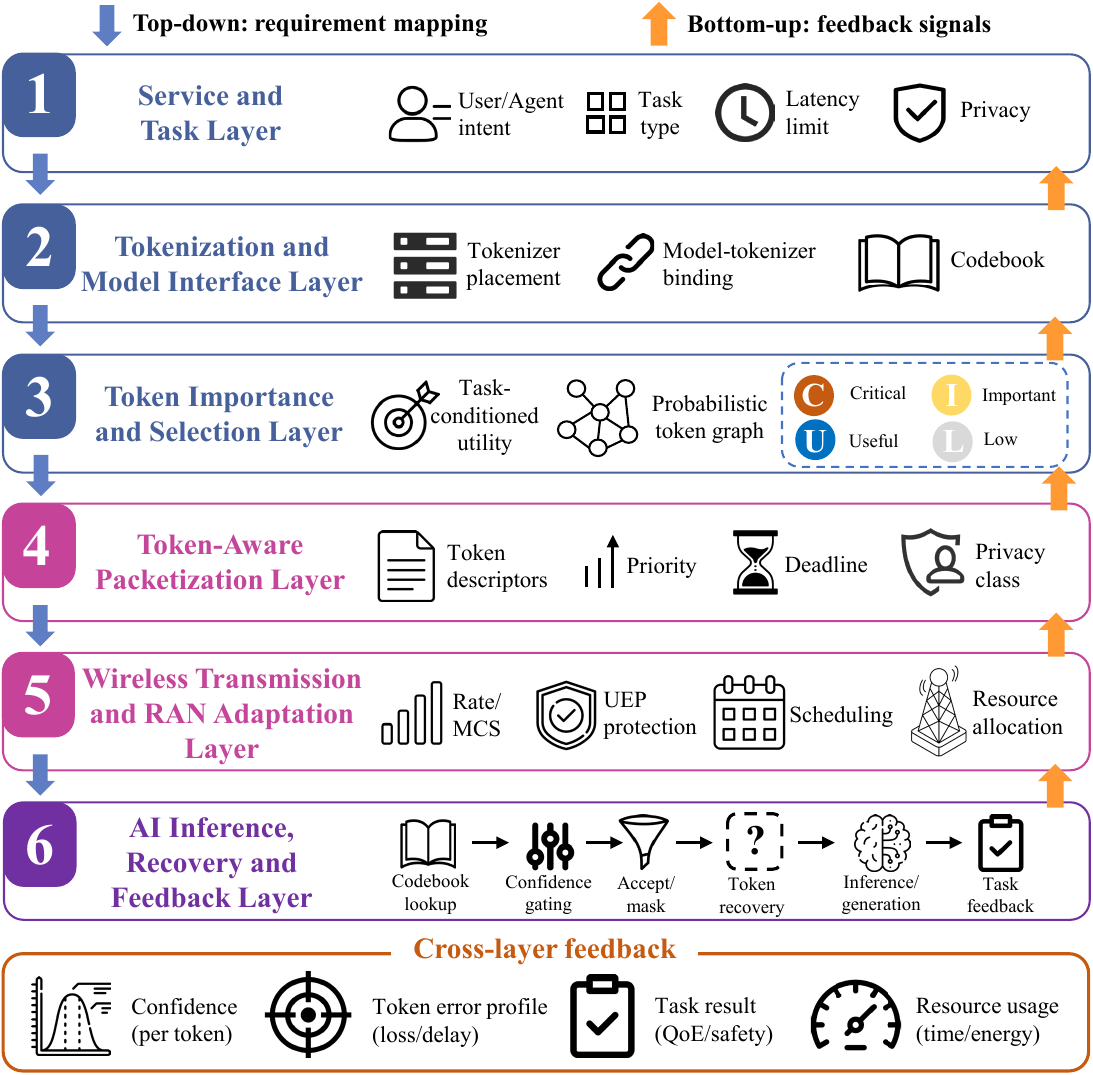}
    \caption{Closed-loop framework for ToC.}
    \label{fig:toc_framework}
\end{figure}

Fig.~\ref{fig:toc_framework} organizes ToC as six logical functions. A CPN can place tokenization, selection, inference, caching, and recovery across end, edge, and cloud resources, while the radio access network (RAN) carries tokens between the selected stages. The framework follows three steps: it forms a compatible task-relevant token set, maps that set to packet and radio actions, and uses receiver inference to decide whether the service can finish or needs another round. Table~\ref{tab:compute_roles} maps these logical functions to physical domains.

\begin{table*}[t]
\centering
\caption{End-Edge-Cloud Roles in Joint Token Computation and Communication}
\label{tab:compute_roles}
\footnotesize
\setlength{\tabcolsep}{3.5pt}
\renewcommand{\arraystretch}{1.10}
\begin{tabularx}{\textwidth}{p{0.09\textwidth} p{0.16\textwidth} p{0.23\textwidth} p{0.20\textwidth} X}
\toprule
\textbf{Domain} & \textbf{AI Resources} & \textbf{Token Computation} & \textbf{Token Communication} & \textbf{Orchestration Decision} \\
\midrule
End & Sensors, lightweight models, local cache & Tokenization, privacy filtering, early selection/inference & Selected inputs, local states, actions & Local execution or offloading; token budget; radio energy \\
\midrule
Edge & Specialized models, shared accelerators/cache & PTG selection, fusion, partial inference, recovery & Aggregated tokens, intermediate/KV states, feedback & Service chain; queue-aware placement; cache/recovery location \\
\midrule
Cloud & Large models, global context & Complex reasoning, planning, global recovery & Compact context, responses, tool/action tokens & Model choice; context expansion; backhaul use \\
\midrule
Cross-domain & Model and network runtimes & Capability discovery, placement, migration, state synchronization & Task state, token descriptors, model feedback & Joint decisions under utility, latency, energy, and privacy targets \\
\bottomrule
\end{tabularx}
\end{table*}

\subsection{Service Requirements, Model Interface, and Token Selection}
The first stage begins with user or agent intent, the current state, and the success criterion. The service forms a task profile containing a token error budget and limits on latency, energy, privacy, and model uncertainty. This profile changes with the interaction. A follow-up question can shift the relevant visual region, while a robot state change can shorten an action deadline. The profile states what evidence is needed and by when, without exposing the prompt or token content to the network.

The end-edge-cloud orchestrator then places the required token computation. It can keep privacy filtering and urgent inference on the device, move multimodal fusion and selection to an edge model, or use a cloud model for complex reasoning. It bases this choice on its internal view of energy, queues, model availability, privacy, and deadlines. This resource state remains inside the computation platform and is not added to ToC packet headers.
The chosen nodes also establish a valid model interface. They bind the stream to a tokenizer, codebook, and model version and exchange authenticated version information. Cached capability records reduce repeated negotiation. If direct token exchange is unavailable, the service can fall back to compressed raw data or a shared representation. The result is a candidate token pool with a valid interface state.

The selection function evaluates this pool under the task profile and radio budget. Attention, confidence, and grounding provide local evidence. The PTG combines these signals with complementary and redundant relationships, while channel state gives delivery probability and radio cost. Selection maximizes expected joint task utility and passes a compatible token set with token descriptors to packetization.

\subsection{Token-Aware Packetization and RAN Adaptation}
The second stage begins when packetization receives the selected set and its descriptors. Tokens with similar deadlines and protection needs can share a protocol unit, whereas a critical token should be isolated from background context. PTG dependencies show the risk of losing related evidence together. Mutually recoverable context can be spread across independently protected packets, while jointly critical tokens can be separated or given independent redundancy. Payloads remain encrypted, and headers expose only the token attributes needed for network control.

Packet size balances header overhead, retransmission granularity, and common-loss risk. Progressive delivery first sends indispensable evidence and then adds context only when receiver confidence is too low. Packetization therefore converts token relationships into ordered traffic classes without asking the network to interpret model semantics.

The RAN maps token class and deadline to link adaptation, UEP, HARQ, and scheduling. Critical packets can receive stronger coding, low-latency grants, or more retransmission opportunities. Useful context can use lighter protection, while low-utility content may be delayed or omitted. The RAN uses token descriptors and conventional link information, and it does not need model-load or computation-state fields. If placement changes, the orchestration platform presents the RAN with a revised token flow.

\subsection{AI Inference, Recovery, and Cross-Layer Feedback}
The final stage evaluates the evidence that survives transmission. Valid identifiers are mapped through the matched codebook, while missing or unreliable tokens are marked as erasures before inference. Task confidence and unresolved token groups then determine one of four actions: accept the output, perform model-side recovery, retransmit lost evidence, or request additional context. This choice separates transmission failure from insufficient task evidence.

The PTG estimates whether the received neighborhood contains enough evidence for masked-token prediction, model completion, or task-specific correction. Loss of an indispensable token can justify retransmission. If all selected tokens arrived but the task remains ambiguous, the receiver instead requests new evidence. The remaining deadline and channel state determine whether another round is useful.

Feedback returns to the function that can correct the failure. Changed intent updates the task profile; an interface mismatch triggers tokenizer or codebook negotiation; unresolved evidence revises token selection; correlated loss changes packetization; and link measurements update protection. Cache validity or model availability can also cause the orchestrator to relocate the next computation stage or synchronize state before continuing. 
This failure-specific loop avoids unnecessary retransmission and prevents fluent model completion from hiding missing critical evidence.

\section{ToC for Emerging Applications}
\begin{figure*}[t]
    \centering
    \includegraphics[width=0.8\linewidth]{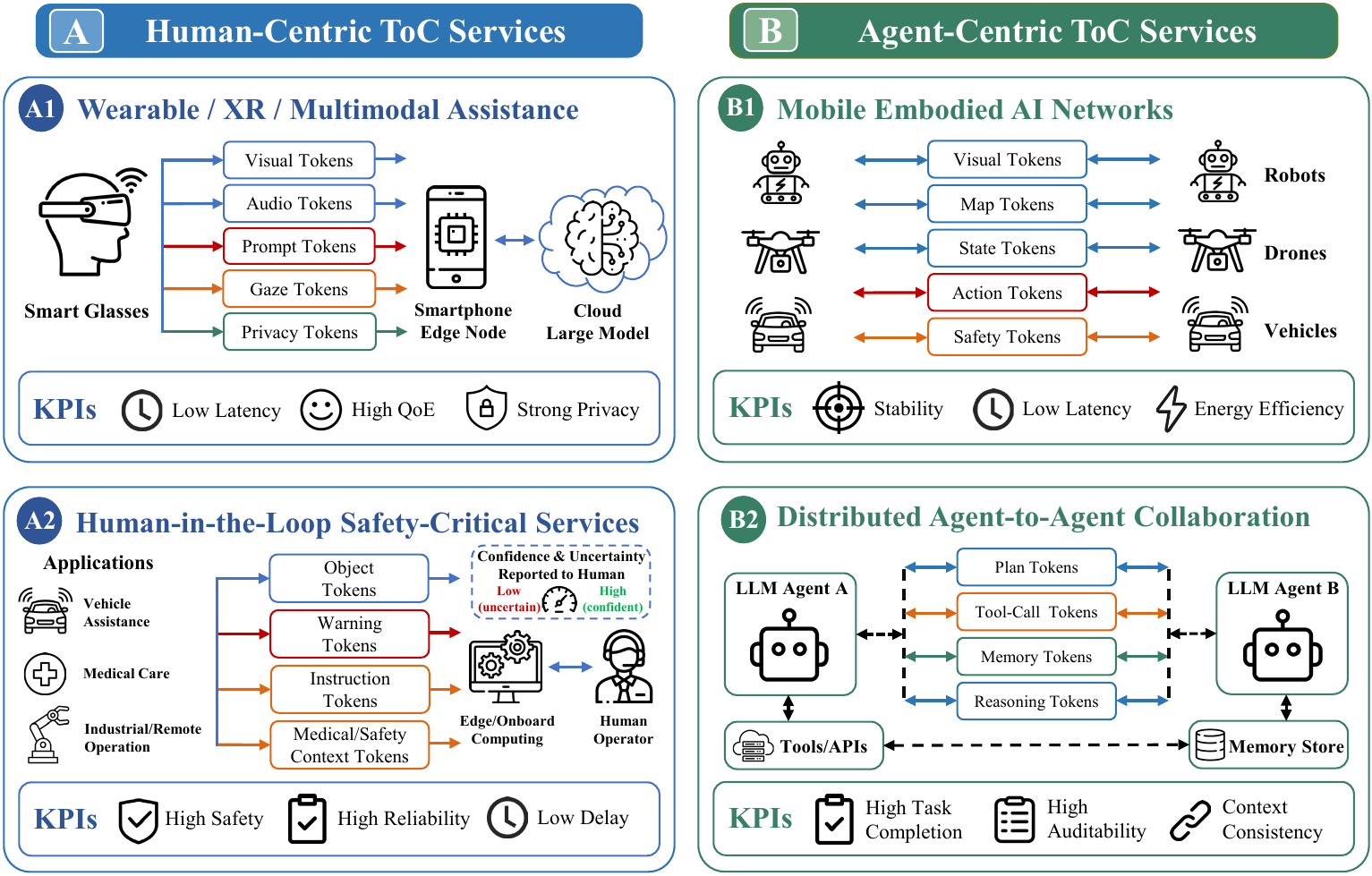}
    \caption{Representative human-centric and agent-centric ToC services and their key performance indicators (KPIs).}
    \label{fig:toc_applications}
\end{figure*}

This section applies the framework to four representative services. Human-centric services present model output to a person, while agent-centric services send output directly to software or physical agents. Fig.~\ref{fig:toc_applications} shows the application taxonomy and their respective workflows.

\subsection{Human-Centric ToC Services}
Human-centric ToC must deliver useful evidence quickly while preserving privacy and presenting uncertainty clearly. Wearable and extended reality (XR) assistance emphasizes responsive multimodal interaction, while safety-critical assistance adds stricter rules for warnings and instructions.

\subsubsection{Wearable/XR/Multimodal Assistance}
A typical service connects a lightweight wearable to a phone or edge node and a cloud foundation model~\cite{Du_2024}. The wearable captures visual and audio context with the prompt, gaze, or gesture. It can perform lightweight tokenization, while the edge masks private content, applies PTG-assisted selection, and caches stable scene or preference tokens. The cloud uses the compact context for complex reasoning. A delayed gaze token may refer to the wrong image region, so modality and timing must remain aligned. Progressive transmission first sends the token set with the highest joint utility. The cloud finishes when confidence is sufficient or asks for more evidence. This chain reduces uplink traffic and avoids sending faces, screens, or documents that are not needed for the request.

\subsubsection{Human-in-the-Loop Safety-Critical Services}
Safety-critical assistance can use a local or edge model for fast detection and a cloud model for broader reasoning or explanation. Warning, instruction, and action-related tokens receive short deadlines and strong integrity protection; supporting context can arrive later. An urgent warning should not wait for a remote model when local evidence already meets the decision threshold. Conversely, cloud reasoning can be requested when time permits and uncertainty remains high. A warning that arrives after its validity interval is marked as expired even if decoding succeeds. At the receiver, received, recovered, uncertain, and missing evidence are shown separately. Recovery is accepted only above a service-specific confidence threshold; otherwise the system requests evidence or enters a defined fail-safe mode.

\subsection{Agent-Centric ToC Services}
Agent-centric ToC sends model output directly into planning, tool execution, or control. Physical agents depend on fresh state and bounded delay, while software agents depend on the integrity and version consistency of plans, tool calls, and memory.

\subsubsection{Mobile Embodied AI Networks}
Robots, drones, and vehicles can keep immediate control and safety checks on the device, use an edge model for multi-agent perception and short-horizon planning, and call a cloud world model for long-horizon reasoning. Their loops exchange object, map, trajectory, state, action, and safety tokens. PTG-assisted selection reduces dense perception traffic by prioritizing hazards and regions that resolve uncertainty in the current plan. Perception context may tolerate partial loss or recovery, whereas action and safety tokens require bounded delay and high integrity. Observation and trajectory tokens also carry validity intervals, which means once the physical state changes, correct decoding does not make old information safe for control. Feedback reports stale or conflicting state so that the next round refreshes the evidence most relevant to the shared plan.

\subsubsection{Distributed Agent-to-Agent Collaboration}
Distributed LLM-based agents operate across device, edge, and cloud nodes rather than on one server. Computation can be placed near private data, a tool, or a memory store, while wireless links carry plans, tool names and arguments, results, memory references, and reasoning summaries. A short authorization token can determine an execution path, so it must remain bound to the correct plan and context version. Agents can exchange concise summaries, reference cached memory, and request evidence when plans disagree. Versioned acknowledgments detect results from an earlier state. When a function or agent moves, its plan, memory references, and pending tool state must be synchronized before execution continues. Token-aware logs then distinguish wireless loss, uncertain recovery, stale context, and planning errors and direct the next step toward retransmission, context refresh, or plan revision.

Across the four services, computation placement decides where tokens are produced and consumed, while ToC decides which tokens cross each wireless link and how they are delivered.

\section{Case Study and Performance Evaluation}
We evaluate ToC in a wearable VQA service. Smart glasses or a nearby edge node convert a first-person image into visual token identifiers and select question-relevant tokens, and a cloud VLM produces the answer. The evaluation measures the resulting VQA score and uplink latency.

\begin{figure}[t]
    \centering
    \includegraphics[width=\linewidth]{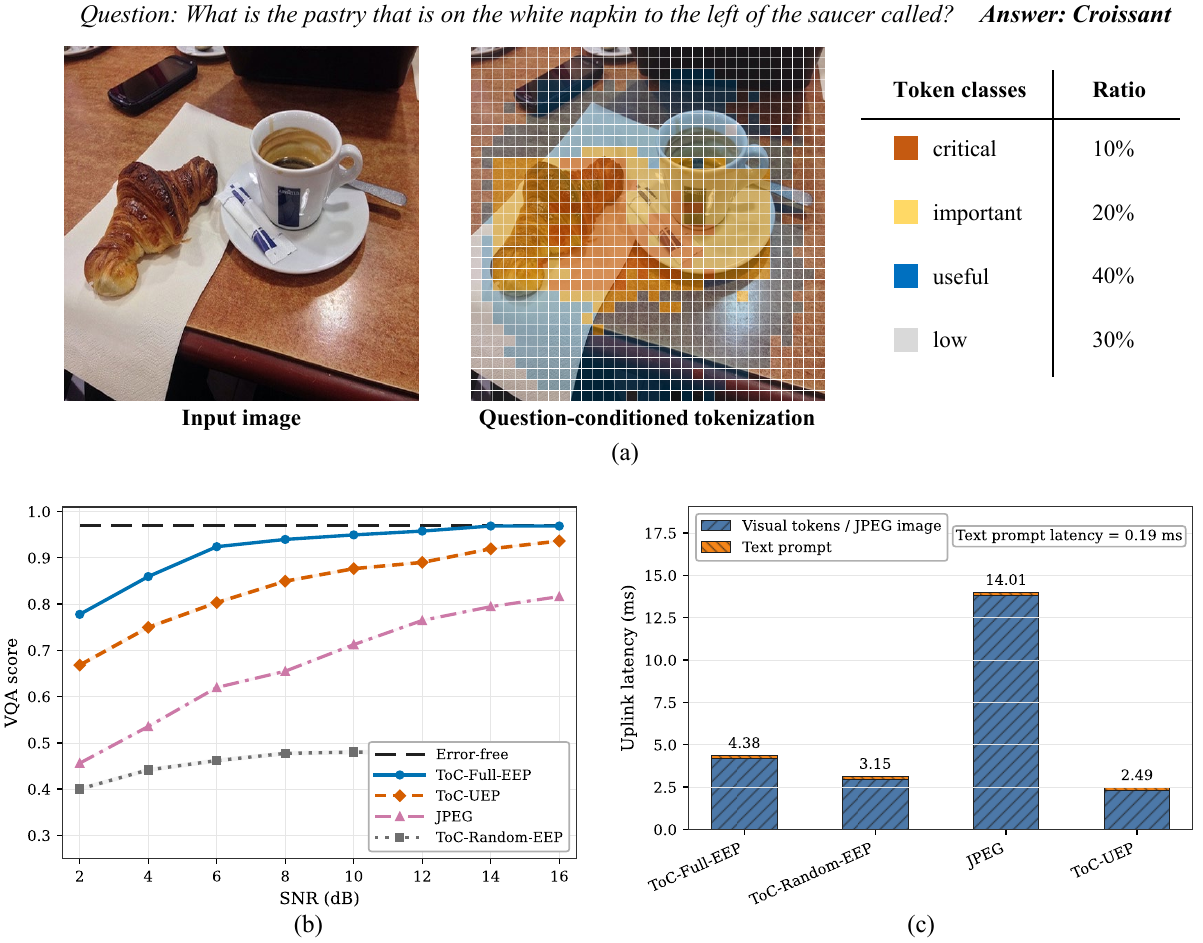}
    \caption{Wearable VQA case study. (a) An example of PTG-assisted question-conditioned token classification. (b) VQA score versus SNR. (c) Uplink latency at $\mathrm{SNR}=4$ dB.}
    \label{fig:case_study}
\end{figure}

\subsection{Experimental Setup and Benchmarks}
The evaluation uses a filtered GQA subset that emphasizes object relations and compositional reasoning~\cite{Hudson_2019_CVPR}. The matched interface combines the Emu3 vision tokenizer and Emu3-Chat~\cite{wang2024emu3nexttokenpredictionneed}; each $256\times256$ image becomes a $32\times32$ token grid. A PTG-assisted predictor uses the question, semantic-program cues, and object grounding to assign the four utility classes in Fig.~\ref{fig:case_study}(a). The channel introduces signal-to-noise ratio (SNR)-dependent packet erasures. Equal error protection (EEP) treats all transmitted tokens equally, whereas UEP protects higher-utility classes more strongly. The reliably delivered prompt adds a common $0.19$ ms.

Five schemes are compared. ``Error-free'' uses the clean full grid. ``ToC-Full-EEP'' sends the full grid with EEP. ``ToC-Random-EEP'' randomly selects the same token count as ``ToC-UEP'', which omits low-utility tokens and uses UEP. ``JPEG'' sends a conventionally compressed image. Thus, the ``ToC-Random-EEP'' and ``ToC-UEP'' comparison measures the joint effect of question-conditioned selection and UEP under the same token budget.

\subsection{Results and Insights}
In Fig.~\ref{fig:case_study}(a), high-utility tokens cover the queried objects and their spatial relation, illustrating a jointly useful PTG subgraph. Fig.~\ref{fig:case_study}(b) shows that ``ToC-Full-EEP'' has the highest score among the transmission schemes and approaches the error-free bound as SNR increases. With fewer tokens, ``ToC-UEP'' consistently outperforms ``ToC-Random-EEP'' and ``JPEG''. This gap reflects the joint benefit of task-conditioned selection and class-dependent protection.

At $\mathrm{SNR}=4$ dB, Fig.~\ref{fig:case_study}(c) reports uplink latencies of $2.49$ ms for ``ToC-UEP'', $3.15$ ms for ``ToC-Random-EEP'', $4.38$ ms for ``ToC-Full-EEP'', and $14.01$ ms for ``JPEG''. The same-budget comparison shows that token choice matters as much as token count. Random selection also saturates early because stronger channels cannot restore task evidence that was never selected. The gap to full-token transmission shows the remaining tradeoff: more context can improve VQA accuracy but increases communication cost. Receiver confidence can therefore guide whether the end or edge sends a compact subset or an additional token round.

\section{Research Directions and Challenges}
Deployable ToC requires compatible model interfaces, stable state transmission, secure offloading, and practical coordination between model runtimes and wireless networks.

\subsection{Model Compatibility and State Synchronization}
A token identifier is meaningful only under a particular tokenizer, vocabulary, codebook, and embedding interface. These interfaces vary across vendors, modalities, and model versions; embeddings and KV states are even more model-specific. ToC nodes must discover supported formats, authenticate versions, bind tokens to the intended model, and fall back to compressed raw data when compatibility is unavailable.

Moving token computation also requires state synchronization. A model or function cannot resume safely until its tokenizer version, cached context, memory references, and pending requests agree with the previous stage. Direct token translation may introduce semantic drift, while detokenization and retokenization add delay and privacy exposure. Versioned handover, cache invalidation, and rollback are therefore as important as format negotiation.

\subsection{Token-Aware QoS and End-Edge-Cloud Orchestration}
Existing quality-of-service (QoS) controls specify rate, delay, error probability, and priority, but not token utility or recoverability. A minimal ToC descriptor can carry service type, token class, deadline, recovery option, and retransmission priority. It should remain compact and reveal no semantic content beyond what the RAN needs for scheduling.

The end-edge-cloud orchestrator can combine task feedback with its internal view of model availability, queueing, energy, and cache state. It then places tokenization, inference, and recovery, selects a model service chain, and presents the resulting token flow to the network. Important open questions are how often this placement should change, how to prevent oscillation between nodes, and how to balance orchestration overhead against latency and task utility.

\subsection{Security, Privacy, and Verifiable Execution}
Tokens can expose intent, objects, locations, medical context, tool calls, and agent decisions even when raw data are withheld. Encryption protects payloads, but timing, token frequency, and visible attributes may still leak task information. Tool, action, and memory tokens also enlarge the attack surface, where injection, modification, replay, or reordering can trigger unsafe operations or corrupt persistent context. ToC therefore needs token-level authentication, authorization, freshness, and access control.

Offloaded token computation adds another trust boundary. A service must verify which model and state produced a result, while recovered tokens should remain bound to their evidence and model version. Attested execution, protected state transfer, trustworthy routing, and auditable recovery are promising building blocks. High-risk services must also be able to reject a plausible recovery when its provenance or confidence is insufficient.

\subsection{Practical Deployment}
Tokenization, graph inference, selection, and recovery consume time, memory, and energy. Device processing reduces traffic and raw-data exposure but uses battery power; cloud processing provides stronger models but needs richer uploads; edge processing trades infrastructure cost for lower delay. Lightweight pointwise selection should remain available when PTG inference is too costly.

Deployment can proceed in steps. Near-term systems can carry token descriptors and use existing priority scheduling. Later systems can add token-aware HARQ, UEP, dependency-aware packetization, and model feedback. The maintenance of stable interfaces among orchestration platforms, model runtimes, transmission functions and RAN controllers is important. However, it is equally crucial that each interface exposes only the information required by the receiving layer.

\section{Conclusions}
This article presented ToC as a model-native interface between distributed token computation and wireless delivery. We reveal that network reliability should not treat all tokens equally, because service performance depends on the joint utility, dependency, freshness, and recoverability of the delivered token set. The proposed framework therefore coordinates computation placement across end, edge, and cloud nodes with token selection, dependency-aware packetization, radio protection, model-side recovery, and task feedback. The PTG moves beyond independent token scores by capturing joint evidence, while the wearable VQA case study shows that task-aware selection and UEP can preserve model performance with lower communication latency. Future work should develop interoperable tokenizer and model interfaces, stable state synchronization, token-aware QoS mechanisms, secure and verifiable offloading, and lightweight orchestration methods that balance task utility, latency, energy, and privacy in practical deployments.

\bibliographystyle{IEEEtran}
\bibliography{ref}

\end{document}